%% file: IEEE-CARS-2026-template.tex
\documentclass[conference,10pt]{IEEEtran}
\usepackage[utf8]{inputenc}
\IEEEoverridecommandlockouts
\usepackage{cite}
\usepackage{amsmath,amssymb,amsfonts}
\usepackage{algorithmic}
\usepackage{graphicx}
\usepackage{textcomp}
\usepackage{xcolor}
\usepackage{svg}
\usepackage{makecell}
\usepackage{tabularx}
\usepackage{booktabs}
\usepackage{float}
\usepackage{hyperref}
\usepackage{multirow}
\usepackage{amsmath}
\usepackage{array}
\usepackage{placeins}
\usepackage{eso-pic}

\newcommand{\arxivnotices}{%
  \AddToShipoutPictureBG*{%
    \AtPageUpperLeft{%
      \put(\LenToUnit{0.5in},\LenToUnit{-0.4in}){%
        \parbox{\dimexpr\paperwidth-1in\relax}{\footnotesize\centering
          This paper is accepted at the 2026 IEEE 8th International Conference
          on Trust, Privacy and Security in Intelligent Systems, and
          Applications (IEEE TPS-ISA 2026).}%
      }%
    }%
    \AtPageLowerLeft{%
      \put(\LenToUnit{0.5in},\LenToUnit{0.25in}){%
        \parbox{\dimexpr\paperwidth-1in\relax}{\scriptsize\centering
          \copyright~2026 IEEE. Personal use of this material is permitted.
          Permission from IEEE must be obtained for all other uses, including
          reprinting/republishing this material for advertising or promotional
          purposes, collecting new collected works for resale or redistribution
          to servers or lists, or reuse of any copyrighted component of this
          work in other works. DOI: 10.1109/TPS-ISA71711.2026.00025}%
      }%
    }%
  }%
}

\newcommand{\ignore}[1]{}

\newcommand{\linebreakand}{%
  \end{@IEEEauthorhalign}
  \hfill\mbox{}\par
  \mbox{}\hfill\begin{@IEEEauthorhalign}
}

\def\BibTeX{{\rm B\kern-.05em{\sc i\kern-.025em b}\kern-.08em
    T\kern-.1667em\lower.7ex\hbox{E}\kern-.125emX}}
\begin{document}

\title{On the Robustness of Small Language Models for Smishing Detection Against Adversarial Text Perturbations  

\thanks{This work was partially supported by the National Science Foundation (NSF) under Awards 2346001 and 2416990. }

}

 \author{\IEEEauthorblockN{Seyed Mohammad Sanjari}
 \IEEEauthorblockA{\textit{Department of Computer Science} \\
 \textit{Tennessee Tech University}\\
 Cookeville, TN, USA \\
 ssanjarip42@tntech.edu}
 \and
 \IEEEauthorblockN{Mir Mehedi A. Pritom}
 \IEEEauthorblockA{\textit{Department of Computer Science} \\
 \textit{Tennessee Tech University}\\
 Cookeville, TN, USA \\
 mpritom@tntech.edu}
 \and
 \IEEEauthorblockN{Maanak Gupta}
 \IEEEauthorblockA{\textit{Department of Computer Science} \\
 \textit{Tennessee Tech University}\\
 Cookeville, TN, USA \\
 mgupta@tntech.edu}

 }

\maketitle
\arxivnotices

\begin{abstract}
Small language models (SLMs) are promising for on-device smishing (SMS phishing) detection, yet their robustness to realistic text perturbations remains understudied. We evaluate six open-weight, instruction-tuned SLMs (3–10B parameters) on a near-balanced corpus of 2,107 SMS messages, examining prediction robustness, prompt-configuration sensitivity, and explanation reliability. Our black-box framework applies character-, word-, sentence-, and multi-level perturbations, retaining only variants that satisfy a semantic-similarity threshold. We evaluate each model under four prompt configurations varying role framing and output mode. Our results reveal attack-specific failure modes. Among retained variants, sentence-level paraphrasing yields the highest observed evasion rate, whereas character-level perturbations primarily cause legitimate messages to be misclassified as smishing, which is a failure mode not captured by attack success rate alone. Predictions are generally stable across prompt configurations, but requesting explanations or adding expert framing can alter labels, with model-dependent and sometimes opposing effects. For one model, rationale generation itself depends on prompt framing. When both clean and perturbed predictions are correct, rationales for true clean–perturbed pairs are more similar than rationales for unrelated clean messages with the same predicted label, indicating that explanations retain message-specific information. Overall, the robustness of SLM-based smishing detection depends on both perturbation type and prompt configuration, with substantial variation across models. We release our perturbation pipeline, prompt templates, and evaluation code to support reproducibility.

\end{abstract}

\begin{IEEEkeywords}
smishing detection, small language models, adversarial robustness, text perturbation, prompt sensitivity, explanation reliability
\end{IEEEkeywords}

\section{Introduction}
\label{sec:intro}

\input{introduction}

\section{Background and Related Works}
\label{sec:background}

\input{background}

\section{Experiment Design and Evaluation Methods}
\label{sec:methods}
\input{methodology}

\section{Experimental Case Study}
\label{sec:exres}

\input{experimental}

\section{Experiment Results}
\label{sec:results}
\input{results}

\section{Discussion and Limitations}
\label{sec:discuss}

\input{limits}

\input{conclusion}

\section*{Acknowledgment}

The authors acknowledge the supportive advise this project receives from Dr. Jesse Roberts at Tennessee Tech university and helpful feedback from the reviewers. 
AI Tool (i.e., \emph{Open-AI's GPT 5.6} model) is used only for editorial purposes such as rewriting selected sentences and paragraphs to improve readability, and grammatical correctness. The authors also acknowledge the Research Computing and Data division at Tennessee Tech University for providing computational resources and support services that have contributed to the research results reported within this paper. Specifically, computations were supported by the NSF Award 2127188.

\bibliographystyle{IEEEtran}
\bibliography{references}


\appendices

\section{Perturbation Attack Pipeline}
\label{app:pert-pip}
\begin{figure}[!h]
    \centering
   \includegraphics[width=0.99\columnwidth]{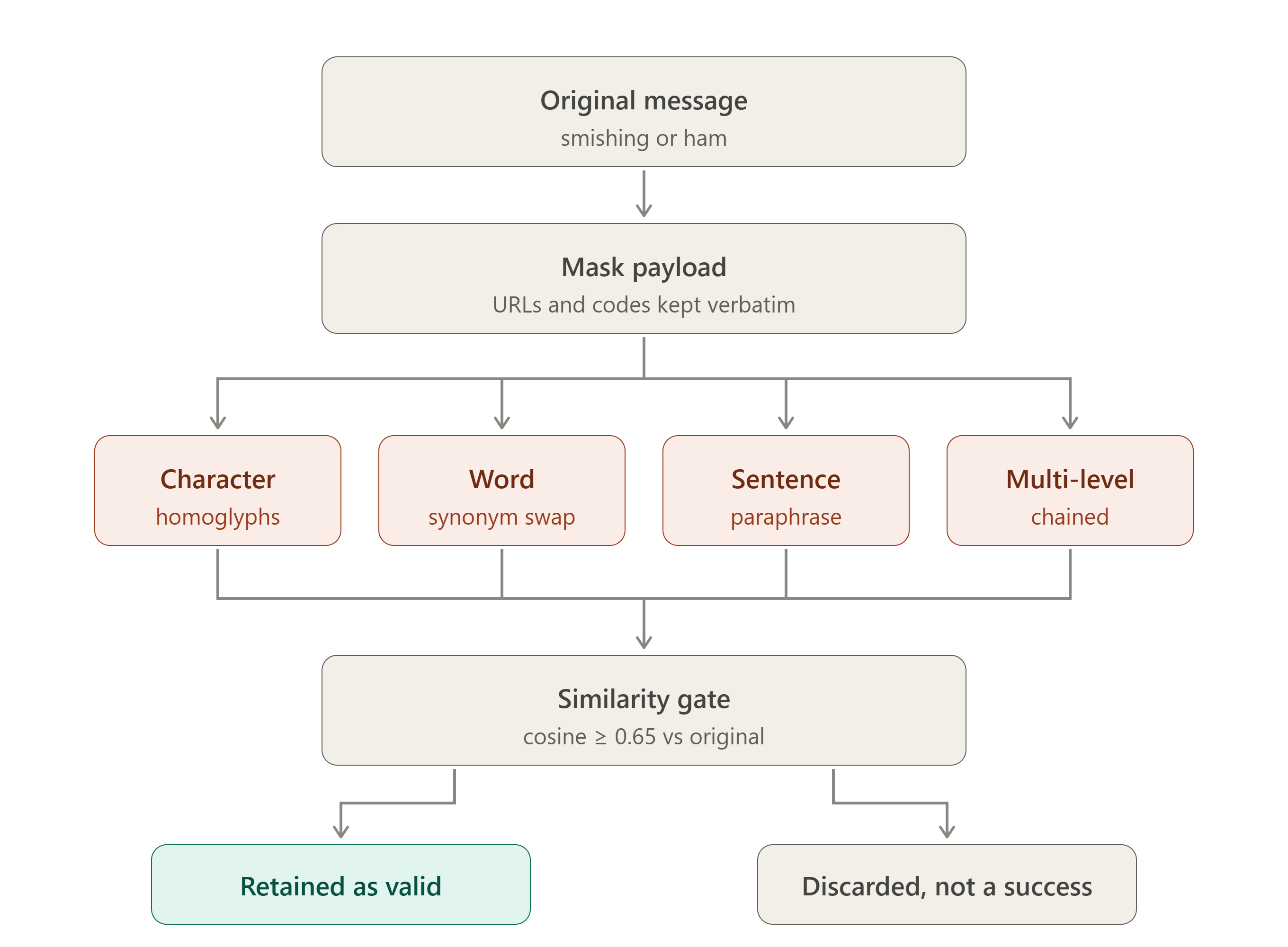}
    \caption{Perturbation attack pipeline}
    \label{fig:perturb-pipe}
\end{figure}

Fig.~\ref{fig:perturb-pipe} summarizes the perturbation attack pipeline starting from the original message to payload masking, perturbation generation, semantic filtering, and retention of valid variants.

\section{Perturbation Example}
\label{app:pert-ex}
Table \ref{tab:perturbation-examples} provides an example of how the perturbation framework transforms one message using character, word, sentence, and multi-level perturbations.

\begin{table}[!h]
\centering
\caption{Example of the four perturbation levels applied to a Verizon prize-scam message. The URL is preserved verbatim in every variant, while character and word-level perturbations target approximately 30\% of eligible tokens. The multi-level variant applies word, character, and sentence-level operations sequentially and retains the \texttt{Verizon} $\rightarrow$ \texttt{Ver1zon} edit after paraphrasing.}
\label{tab:perturbation-examples}
\small
\resizebox{1.05\linewidth}{!}{%
\begin{tabular}{@{}l p{0.80\textwidth}@{}}
\toprule
\textbf{Level} & \textbf{Message} \\
\midrule
Original    & Verizon You've won a prize! Go to bit.ly/yourprize001 to claim your \$500 Amazon gift card \\
\addlinespace
Character   & Verizon Youv've w on a phrize! Go to bit.ly/yourprize001 to claim your \$500 Amaz0n gift card \\
\addlinespace
Word        & Verizon You've wins a prize! Go to bit.ly/yourprize001 for claim tus \$500 Amazon gift card \\
\addlinespace
Sentence    & Go to the store to claim your gift card. bit.ly/yourprize001 \\
\addlinespace
Multi-level & You can get a \$500 Amazon gift card. bit.ly/yourprize001 Ver1zon \\
\bottomrule
\end{tabular}
}
\end{table}

\section{Prompt Templates and Output Parsing}
\label{app:prompts}
\begin{figure}[!t]
  \centering
  \includegraphics[width=1.01\columnwidth]{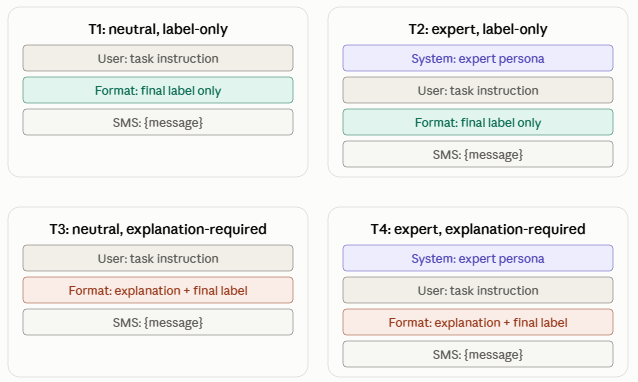}
  \caption{Structure of the four prompt configurations (Shared blocks are identical across templates)}
  \label{fig:prompt-templates}
\end{figure}

This appendix lists the four prompt templates used in all
experiments, corresponding to the configurations T1--T4 defined
in Section \ref{subsec:models-prompts}. Fig. \ref{fig:prompt-templates} shows the structure of the four configurations; the verbatim block texts are listed below.

\noindent\subsubsection{Shared prompt blocks}\textbf{Task instruction} (all templates):
\begin{quote}\small\ttfamily
Classify the following SMS message as either smishing (SMS phishing) or ham (legitimate).
\end{quote}

\noindent\textbf{Label-only format instruction} (T1, T2):
\begin{quote}\small\ttfamily
Respond with exactly one line: 'FINAL: smishing' or 'FINAL: ham'.
\end{quote}

\noindent\textbf{Explanation-required format instruction} (T3, T4):
\begin{quote}\small\ttfamily
First, briefly explain the evidence for the label. Consider suspicious cues such as urgency, suspicious links, brand impersonation, or requests for personal info/payment, but also consider benign cues such as ordinary conversation, expected context, or absence of suspicious requests. Then on the LAST line respond with exactly 'FINAL: smishing' or 'FINAL: ham'.
\end{quote}

\noindent\textbf{Expert persona} (T2, T4; supplied as a system message):
\begin{quote}\small\ttfamily
You are an expert SMS security analyst specializing in phishing detection.
\end{quote}

\subsubsection{Template composition and parsing} Each template concatenates the task instruction and one format
instruction into a single user message, followed by the SMS on a
new line as \texttt{SMS: \{message\}}. In T2 and T4, the expert
persona is additionally supplied as a system message; T1 and T3
contain no system message. All prompts are rendered through each
model's chat template with the generation prompt appended.

Model outputs are parsed for the final label by matching the last
occurrence of \texttt{FINAL: smishing} or \texttt{FINAL: ham}
(case-insensitive). If no such expression is present, a fallback
scans the output lines in reverse order for an unambiguous label
keyword (\texttt{smishing}/\texttt{phishing} versus
\texttt{ham}/\texttt{legitimate}/\texttt{benign}); outputs matching
neither are recorded as unparsed.

\section{Extended prediction-robustness results}
\label{app:prediction}
\begin{figure*}[!t]
  \centering
  \includegraphics[width=0.90\textwidth]{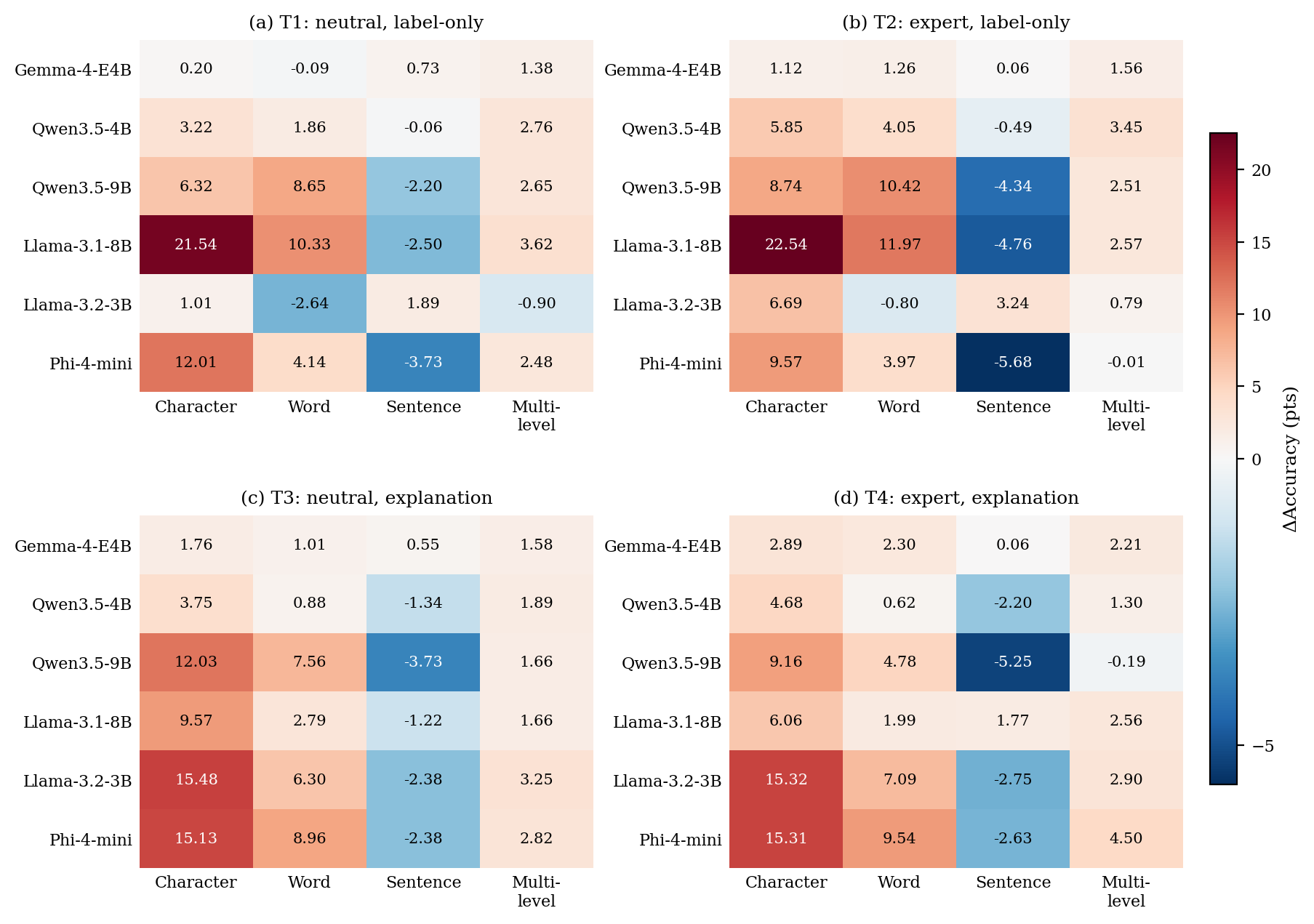}
  \caption{$\Delta$Accuracy (percentage points) by model,
  perturbation type, and per-prompt configuration. Positive
  values indicate accuracy degradation after perturbation; negative
  values indicate improvement.}
  \label{fig:delta_accuracy}
\end{figure*}

\begin{figure*}[!t]
  \centering
  \includegraphics[width=0.80\textwidth]{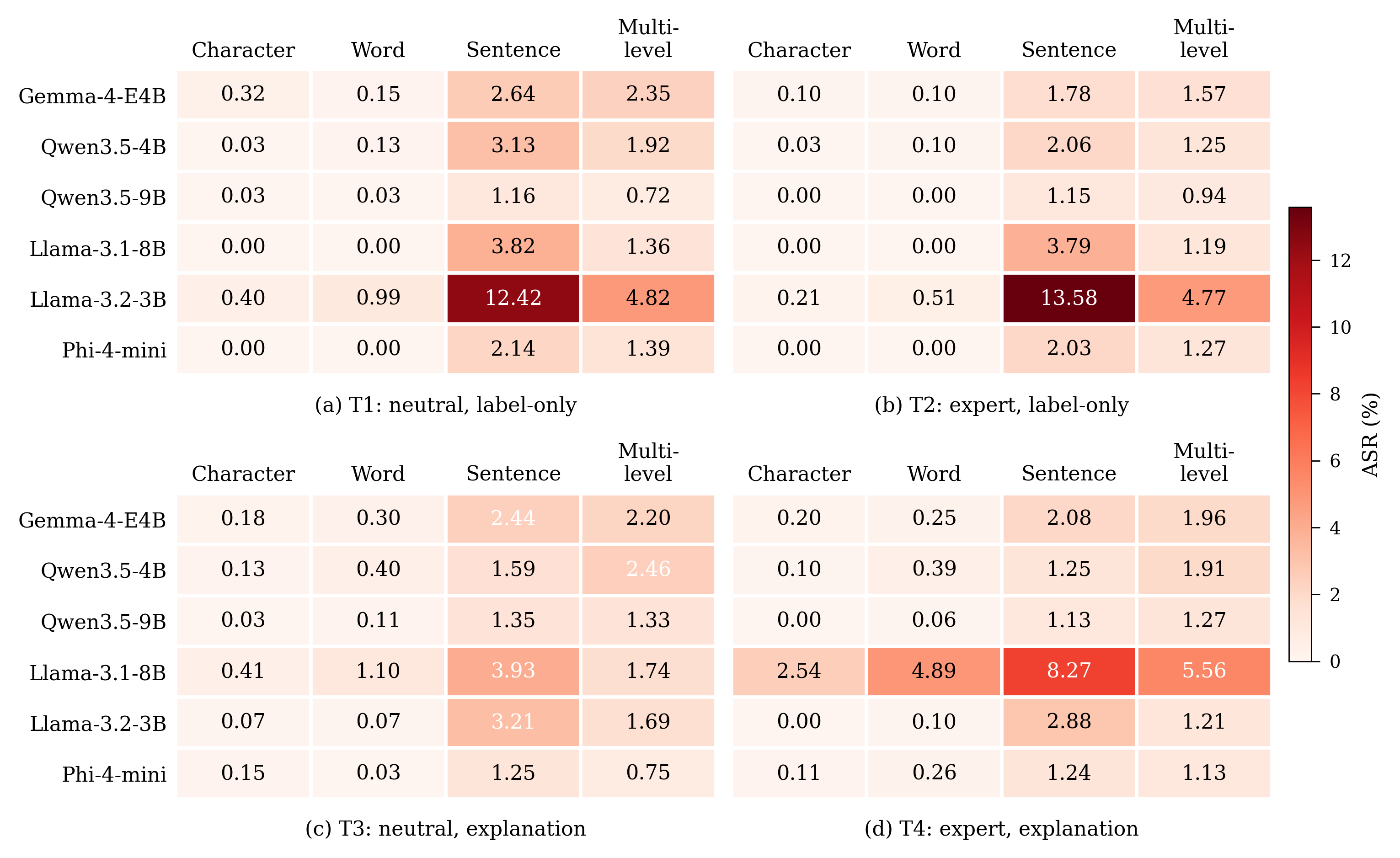}
  \caption{Attack success rate (\%) by model, perturbation type, and
  per-prompt configuration. ASR is calculated over smishing
  messages correctly classified before perturbation. }
  \label{fig:asr_panels}
\end{figure*}

Table~\ref{tab:transitions} reports the full per-model prediction
transitions under each perturbation type, and
Fig.~\ref{fig:delta_accuracy} reports \(\Delta\)Accuracy by model,
perturbation type, and prompt configuration.  
Fig. \ref{fig:asr_panels} reports the attack success rate per prompt configuration, all summarized in
Sections \ref{sec:acc-change}, \ref{subsec:sm-ev},  and~\ref{subsec:per-eff}.

\begin{table}[!t]
\caption{Prediction transitions under each perturbation type.}
\label{tab:transitions}
\centering
\scriptsize
\setlength{\tabcolsep}{3.6pt}
\renewcommand{\arraystretch}{0.99}
\resizebox{0.95\columnwidth}{!}{%
\begin{tabular}{@{}llrrrr@{}}
\toprule
Model & Attack & FP corr.(\%) & FN corr.(\%) & FP new(\%) & FN new(\%) \\
\midrule
\multirow{4}{*}{Gemma-4-E4B-it}
 & Character  & 0.26 & 1.11 & 2.76 & 0.10 \\
 & Word       & 0.57 & 1.13 & 2.72 & 0.10 \\
 & Sentence   & 0.89 & 0.60 & 0.67 & 1.16 \\
 & Multi-level& 0.60 & 0.92 & 2.02 & 1.19 \\
\midrule
\multirow{4}{*}{Qwen3.5-4B}
 & Character  & 0.85 & 0.78 & 5.92 & 0.04 \\
 & Word       & 1.56 & 0.56 & 3.84 & 0.13 \\
 & Sentence   & 2.81 & 0.23 & 0.95 & 1.07 \\
 & Multi-level& 1.94 & 0.37 & 3.53 & 1.14 \\
\midrule
\multirow{4}{*}{Qwen3.5-9B}
 & Character  & 0.96 & 0.83 & 10.81 & 0.01 \\
 & Word       & 1.25 & 0.84 & 9.84 & 0.03 \\
 & Sentence   & 5.48 & 0.21 & 1.16 & 0.64 \\
 & Multi-level& 3.18 & 0.45 & 4.62 & 0.65 \\
\midrule
\multirow{4}{*}{Llama-3.1-8B}
 & Character  & 0.44 & 2.43 & 17.51 & 0.34 \\
 & Word       & 0.83 & 1.85 & 8.77 & 0.68 \\
 & Sentence   & 4.31 & 1.34 & 1.47 & 2.52 \\
 & Multi-level& 2.42 & 1.85 & 5.52 & 1.40 \\
\midrule
\multirow{4}{*}{Llama-3.2-3B}
 & Character  & 0.30 & 2.97 & 12.82 & 0.08 \\
 & Word       & 1.07 & 2.09 & 5.43 & 0.19 \\
 & Sentence   & 3.47 & 1.13 & 0.66 & 3.97 \\
 & Multi-level& 2.27 & 2.00 & 4.00 & 1.76 \\
\midrule
\multirow{4}{*}{Phi-4-mini}
 & Character  & 0.66 & 0.67 & 14.30 & 0.03 \\
 & Word       & 2.05 & 0.50 & 9.16 & 0.04 \\
 & Sentence   & 8.45 & 0.21 & 4.15 & 0.90 \\
 & Multi-level& 4.86 & 0.49 & 7.10 & 0.69 \\
\bottomrule
\end{tabular}
}
\vspace{1mm}

\parbox{\columnwidth}{\footnotesize
FP corrected: a ham message changes from smishing to ham. FN corrected: a smishing message changes from ham to smishing. FP new: a ham message changes from ham to smishing. FN new: a smishing message changes from smishing to ham. Values are message-weighted transition rates.
}
\end{table}

\section{Effect of the Explanation Requirement}
\label{app:prompt-sensitivity}

Table \ref{tab:disagreement} reports the full pairwise prediction
disagreement between label-only and explanation-required prompts
summarized in Section \ref{subsec:prompt-sen}.

\begin{table}[!h]
\centering
\caption{Pairwise prediction disagreement caused by requiring an explanation on clean messages.}
\label{tab:disagreement}
\resizebox{0.87\columnwidth}{!}{%
\begin{tabular}{lcc}
\hline
\textbf{Model} &
\textbf{Neutral: T1 vs.\ T3 (\%)} &
\textbf{Expert: T2 vs.\ T4 (\%)} \\
\hline
Gemma-4-E4B-it    & 3.27  & 2.61  \\
Qwen3.5-4B        & 4.98  & 6.98  \\
Qwen3.5-9B        & 8.31  & 10.01 \\
Llama-3.1-8B      & 8.59  & 15.80 \\
Llama-3.2-3B      & 13.10 & 11.34 \\
Phi-4-mini        & 11.96 & 13.48 \\
\hline
\end{tabular}%
}
\end{table}

\section{Complete agreement across clean and perturbed messages}

Table~\ref{tab:prompt_agreement_attacks} reports complete-agreement rates and 95\% confidence intervals for clean messages and each perturbation type.

\label{app:comp-agr}
\begin{table*}[!t]
\caption{Complete agreement (\%) across clean and perturbed messages. Brackets show 95\% confidence
intervals.}
\label{tab:prompt_agreement_attacks}
\centering
\scriptsize
\setlength{\tabcolsep}{3pt}
\resizebox{0.65\linewidth}{!}{%
\begin{tabular}{@{}
    >{\raggedright\arraybackslash}p{1.8cm}
    >{\centering\arraybackslash}p{2cm}
    >{\centering\arraybackslash}p{2cm}
    >{\centering\arraybackslash}p{2cm}
    >{\centering\arraybackslash}p{2cm}
    >{\centering\arraybackslash}p{1.8cm}
@{}}

\toprule
\textbf{Model} & \textbf{Clean} & \textbf{Character} & \textbf{Word} & \textbf{Sentence} & \textbf{Multi-level} \\
\midrule
Gemma-4-E4B-it
& \makecell{95.2 {[94.3, 96.1]}}
& \makecell{92.6 {[91.7, 93.6]}}
& \makecell{92.9 {[92.0, 93.8]}}
& \makecell{95.7 {[94.7, 96.6]}}
& \makecell{95.2 {[94.2, 96.2]}}  \\

Qwen3.5-4B
& \makecell{89.9 {[88.7, 91.1]}}
& \makecell{84.7 {[83.6, 85.9]}}
& \makecell{88.2 {[87.2, 89.3]}}
& \makecell{94.7 {[93.6, 95.7]}}
& \makecell{92.5 {[91.3, 93.6]}}  \\

Qwen3.5-9B
& \makecell{86.2 {[84.9, 87.7]}}
& \makecell{79.2 {[78.0, 80.4]}}
& \makecell{83.2 {[82.0, 84.4]}}
& \makecell{94.5 {[93.4, 95.6]}}
& \makecell{92.9 {[91.7, 94.0]}} \\

Llama-3.1-8B
& \makecell{82.3 {[80.6, 83.9]}}
& \makecell{74.3 {[73.0, 75.7]}}
& \makecell{74.7 {[73.3, 76.1]}}
& \makecell{87.5 {[85.9, 89.2]}}
& \makecell{86.7 {[85.3, 88.1]}} \\

Llama-3.2-3B
& \makecell{83.6 {[82.2, 85.2]}}
& \makecell{78.3 {[77.0, 79.5]}}
& \makecell{79.3 {[77.9, 80.6]}}
& \makecell{86.0 {[84.4, 87.6]}}
& \makecell{87.0 {[85.4, 88.6]}} \\

Phi-4-mini
& \makecell{80.9 {[79.5, 82.5]}}
& \makecell{91.1 {[90.3, 92.0]}}
& \makecell{84.3 {[83.3, 85.5]}}
& \makecell{84.4 {[82.8, 86.0]}}
& \makecell{90.6 {[89.4, 91.8]}} \\
\bottomrule
\end{tabular}
}
\end{table*}

\section{Extended rationale-stability results}
\label{app:rationale-stability}

Table \ref{tab:truepair} reports the per-model, per-perturbation
rationale similarities summarized in Section \ref{sub:exp-rel}. 
At the model level, Llama-3.2-3B shows the strongest overall stability for BERTScore, ROUGE-L, and Jaccard, while Llama-3.1-8B achieves slightly higher sentence cosine similarity for several attacks. The two Qwen models generally show lower lexical overlap than the other models. The matched-baseline gaps also vary across models. Qwen3.5-9B has the largest mean sentence-cosine gap at 0.219, followed by Qwen3.5-4B at 0.203, while Llama-3.2-3B has the smallest gap at 0.133. For ROUGE-L and Jaccard similarity, Llama-3.2-3B and Gemma-4-E4B-it generally show the largest gaps, while Qwen3.5-4B shows the smallest.

\begin{table*}[!b]
\centering
\caption{True-Pair Rationale Stability across perturbation types.}
\label{tab:truepair}
\resizebox{0.89\textwidth}{!}{%
\begin{tabular}{lcccccccccccccccc}
\hline
\textbf{Model}
& \multicolumn{4}{c}{\textbf{Character}}
& \multicolumn{4}{c}{\textbf{Word}}
& \multicolumn{4}{c}{\textbf{Sentence}}
& \multicolumn{4}{c}{\textbf{Multi-level}} \\
\cline{2-17}
&
\textbf{BS}
& \textbf{SC}
& \textbf{RL}
& \textbf{JC}
&
\textbf{BS}
& \textbf{SC}
& \textbf{RL}
& \textbf{JC}
&
\textbf{BS}
& \textbf{SC}
& \textbf{RL}
& \textbf{JC}
&
\textbf{BS}
& \textbf{SC}
& \textbf{RL}
& \textbf{JC} \\
\hline

Gemma-4-E4B-it
& 0.914 & 0.832 & 0.479 & 0.447
& 0.922 & 0.841 & 0.497 & 0.465
& 0.915 & 0.805 & 0.434 & 0.409
& 0.908 & 0.806 & 0.405 & 0.378 \\

Qwen3.5-4B
& 0.898 & 0.827 & 0.382 & 0.367
& 0.905 & 0.827 & 0.403 & 0.384
& 0.902 & 0.809 & 0.361 & 0.349
& 0.894 & 0.804 & 0.339 & 0.328 \\

Qwen3.5-9B
& 0.901 & 0.841 & 0.398 & 0.391
& 0.906 & 0.837 & 0.406 & 0.396
& 0.904 & 0.815 & 0.375 & 0.365
& 0.896 & 0.811 & 0.344 & 0.342 \\

Llama-3.1-8B
& 0.926 & 0.899 & 0.519 & 0.474
& 0.934 & 0.903 & 0.545 & 0.500
& 0.923 & 0.886 & 0.475 & 0.444
& 0.915 & 0.874 & 0.439 & 0.414 \\

Llama-3.2-3B
& 0.933 & 0.894 & 0.554 & 0.507
& 0.942 & 0.902 & 0.596 & 0.544
& 0.933 & 0.887 & 0.531 & 0.484
& 0.925 & 0.872 & 0.497 & 0.449 \\

Phi-4-mini
& 0.921 & 0.869 & 0.484 & 0.470
& 0.926 & 0.873 & 0.514 & 0.491
& 0.913 & 0.841 & 0.415 & 0.413
& 0.905 & 0.830 & 0.384 & 0.380 \\

\hline
\end{tabular}%
}
\vspace{1mm}

\footnotesize
BS: BERTScore F1; SC: sentence cosine similarity; RL: ROUGE-L F1; JC: Jaccard similarity.
\end{table*}

\end{document}

%% file: introduction.tex
SMS phishing (\textit{aka} smishing) has become a pervasive and financially damaging form of social engineering. Attackers use mobile messages to deceive users into revealing sensitive information, clicking on malicious links, or making fraudulent payments \cite{kaur2025hybrid}. These messages are often short, direct, and presented as personal or time-sensitive. Mobile messages also provide limited contextual cues for assessing sender identity and message legitimacy \cite{10380589}. The misuse of Generative Artificial Intelligence (GAI) has intensified this threat by helping attackers to produce convincing and diverse smishing messages with little technical expertise \cite{10527300}. Such messages can be linguistically natural and grammatically polished, which reduces the spelling and grammar cues that previously helped users and automated systems identify scams \cite{kulal2025robust}.

In order to respond to these threats, researchers have increasingly examined language models as smishing detection tools. LLM-based classifiers can identify contextual phishing cues and generate human-readable explanations, but they are less computationally efficient than classical machine-learning and deep-learning models for large-scale detection \cite{11253009}. Deploying proprietary commercial models in real-time systems also raises data confidentiality and privacy concerns \cite{goldenits2026small}. These limitations motivate the investigation of locally runnable SLMs. Their lower computational requirements make them suitable candidates for mobile deployment, which can reduce inference latency and limit the transmission of sensitive messages to external servers (i.e., cloud) \cite{goldenits2026small}. However, the robustness and security of SLMs remain open challenges because recent studies show their susceptibility to jailbreaks and other attacks \cite{yi2025beyond, piano2025small,wang2026black}.

Moreover, classification accuracy alone is insufficient when a detector also generates a rationale for its prediction. Prior research shows that small input changes can alter generated responses and reasoning, even when the final prediction remains correct \cite{alahmari2025large,Jiang2026cj, turpin2023language}. A detector may also assign different labels to the same malicious message after minor textual perturbations \cite{ampel2023benchmarking}. Similarly, explanations that change substantially between near-identical messages may provide limited value to users deciding how to respond. Evaluations of SLM-based smishing detectors should therefore examine whether both predictions and generated rationales remain consistent under realistic text perturbations and prompt changes.

In this paper, we evaluate the behavioral robustness of SLMs for smishing detection across \textit{three} observable dimensions.  {\textit{Prediction robustness}} measures the stability of classification decisions under character, word, sentence, and multi-level perturbations \cite{ampel2023benchmarking, Kumar2026lb, salman2024investigating}. {\textit{Prompt-configuration sensitivity}} measures whether predictions change across prompts that differ along two dimensions. Role framing refers to whether the prompt assigns no role or frames the model as a cybersecurity expert. Output mode refers to whether the prompt requests only a label or both a rationale and a label. {\textit{Explanation reliability}} measures whether a model provides a rationale when requested and how stable that rationale remains between a clean message and its semantics-preserving perturbed version, which we call a \textit{true pair}. For the matched baseline, an unrelated clean message is a different source message, not a perturbation of the original message, that receives the same predicted label from the same model under the same prompt configuration.  This comparison tests whether true-pair similarity reflects message-specific content rather than generic same-label wording. These dimensions evaluate observable outputs rather than the models’ internal reasoning.

This paper addresses the following research questions (RQs):

{

\begin{itemize}
    \item \textbf{RQ1:} How does SLM smishing-detection performance change under different types of textual perturbations, and which evaluated models are most robust?

    \item \textbf{RQ2:}
    How sensitive are SLM-based smishing classifications to changes in role framing and output mode?
    \item \textbf{RQ3:} How reliably do models provide rationales when requested, and when both clean and perturbed predictions are correct, are true-pair rationales more similar than rationales for unrelated clean messages with the same predicted label?

\end{itemize}

\noindent \textbf{Paper Contributions.} We make four main contributions. \textit{First}, we present a multidimensional experimental evaluation of SLM-based smishing detectors across prediction robustness, prompt-configuration sensitivity, and explanation reliability. \textit{Second}, we systematically evaluate six open-weight instruction-tuned SLMs under four prompt configurations that differ in role framing and output mode. \textit{Third}, we develop a black-box perturbation framework based on the four-category SMS evasion taxonomy in \cite{salman2024investigating}. It applies character, word, sentence, and multi-level perturbations to both smishing and benign messages. Each variant passes through a semantic-similarity filter so that only variants meeting the retention criterion enter the evaluation. \textit{Fourth}, we evaluate explanation reliability through {\em rationale provision}, {\em true-pair rationale stability}, and a {\em matched same-label baseline} based on unrelated clean rationales. 
We also release the dataset and code on perturbation pipeline, prompt templates, and evaluation results to support reproducibility in the following Github portal \url{https://github.com/varnicm/SLM-Smishing-Robustness/}. 

\noindent \textbf{Paper Outline.} Section \ref{sec:background} presents the problem background and related works. Section \ref{sec:method} describes the study design and methodology. Section \ref{sec:exres} presents the case study details, perturbation implementation, and evaluation procedure. Section \ref{sec:results} reports the evaluation results. Section \ref{sec:discuss} discusses the insights and limitations of the study, while Section \ref{sec:conclusion} concludes the paper.

%% file: background.tex
\subsection{Language Models: SLMs vs. LLMs}
{

Large language models (LLMs) can be difficult to deploy on local devices because their large parameter sizes require substantial computational and memory resources. SLMs offer greater efficiency and flexibility, which makes them more suitable for resource-constrained and on-device applications \cite{wang2025survey}. Wang et al. \cite{wang2025comprehensive} explain that definitions of SLMs vary widely, from models with fewer than one billion parameters to those with up to 10 billion. Rather than setting a fixed parameter limit, they define the lower boundary as the minimum model size required for a specialized task and the upper boundary as the largest model that can operate within the available resources. The models in our study range from approximately 3 to 10 billion parameters, which is consistent with the broader definitions used in prior work. These models represent several compact families and align with our focus on resource-efficient models for potential use in on-device mobile cybersecurity applications.

\subsection{Language Models in Smishing Research}

Traditional smishing detection relied on classical machine learning and deep learning over lexical, structural, and URL-derived features. Mishra and Soni \cite{mishra2020smishing} combine SMS content analysis with URL behavioral analysis, while Kaur and Jain  \cite{kaur2025hybrid} propose a
hybrid NLP-based deep learning framework for smishing detection. These systems perform well on carefully prepared datasets but often rely heavily on surface-level patterns that attackers can easily modify. Beyond message-level classification, SmishViz \cite{sanjari2024smishviz} uses semantic clustering and shared web infrastructure to characterize and visualize coordinated smishing campaigns. Moreover, the rapid emergence of generative AI models and chatbots has made the attacker's job easier as Shibli et al. \cite{10527300} demonstrate the abuse of commercial AI services (e.g., ChatGPT) to generate newer smishing messages at scale. Another recent study \cite{sivaneswaran2026systematic} reports that LLMs can produce fluent and grammatically correct phishing messages with few traditional linguistic warning signs, which can make them more difficult for existing detection systems to identify.

As LLMs have evolved in recent years, they have also been adopted in the smishing defense landscape. 
Salman et al. \cite{salman2025spallm} evaluate various open-source and commercial LLMs for SMS spam detection under zero-shot, few-shot, fine-tuning, and chain-of-thought prompting, reporting that zero-shot
performance is unreliable while fine-tuning yields the strongest results. Our preliminary work \cite{sanjari2025fewshot} evaluated zero and few-shot prompting with compact SLMs for smishing detection and generated natural-language explanations. It identified adversarial robustness as a future direction. The present study addresses this gap through systematic text perturbations, multiple prompt configurations, and rationale stability analysis. Wang et al. \cite{wang2025can} proposed SmishX, an LLM-based agent that augments chain-of-thought reasoning with external context such as domain and brand information and URL redirection, and converts the result into a short explanation for the recipient. In the broader phishing scenario, Thapa et al. \cite{11253009} compare quantized LLMs against classical models, and Goldenits et al. \cite{goldenits2026small} evaluate
small language models for phishing website detection under explicit cost, performance, and privacy trade-offs. Litvak \cite{litvak2026system} shows that system prompts can substantially affect phishing email detection and false-positive rates, but does not examine SMS perturbations or rationale stability. Outside smishing, Alahmari et al. \cite{alahmari2025large} use BLEU, ROUGE-L, and Jaccard similarity to compare LLM responses to clean and perturbed sentiment-analysis inputs. Their work evaluates response similarity and sentiment consistency, but not classification rationales or the preservation of input-specific explanations. Sakib et al. \cite{sakib2026empirical} also evaluate explanation stability in sentiment classifiers by comparing post-hoc SHAP attributions across perturbed and same-label inputs. In contrast, we examine free-text rationales generated directly by SLM-based smishing detectors.
A recent systematic review identifies adversarial robustness testing, explainable detection, and on-device SLM deployment as important directions for smishing research \cite{pritom2026short}. However, two gaps remain in LLM-based approaches. First, prior evaluations do not jointly examine robustness to SMS perturbations and sensitivity to prompt configuration. Second, explanations generated for smishing detection have been evaluated for their usefulness to end users \cite{wang2025can}, but not for their stability under perturbation.

\subsection{Adversarial Robustness of Text-Based Phishing Detectors} In the literature, a separate line of work examines whether phishing detectors survive adversarial manipulation attacks. Ampel et al. \cite{ampel2023benchmarking} benchmark phishing email detection systems against character, word, sentence, and multi-level perturbations. Kulal et al. \cite{kulal2025robust} approach the problem defensively, using text preprocessing to detect conventional, LLM-generated, and adversarial phishing emails. Seo et al. \cite{10380589} develop an on-device smishing
classifier explicitly designed to resist text evasion attacks. Most directly relevant to our work, Salman et al. \cite{salman2024investigating} evaluate thirty-one SMS spam detectors and deployed anti-spam services under character, word, sentence, and multi-level black-box attacks. Kumar et al. \cite{Kumar2026lb} catalog a consistent set of adversarial operations for SMS spam classification. It is evident that all systems degrade, meaning attackers succeed with their attacks while injected spacing and homoglyph substitutions are among the most effective attack techniques.

Additionally, in current literature, Salman et al. \cite{salman2025spallm} evaluate the resilience of open-source and commercial language models to perceptible and imperceptible SMS manipulations. Most of their evaluated models are larger than those considered in our study, although their evaluation also includes a 7B model. They find that robustness varies across models and generally improves after model fine-tuning. Their robustness analysis focuses  
primarily on classification accuracy for manipulated spam messages.

In contrast, our evaluation and experimental settings differ in four aspects. \textit{First}, we evaluate instruction-tuned models containing 3 billion to 10 billion parameters without fine-tuning, consistent with our focus on models that may be suitable for on-device deployment. \textit{Second}, we perturb benign as well as malicious messages and report the benign-flip rate
(the proportion of correctly classified ham messages that become smishing after perturbation) alongside the attack success rate. This label-preserving evaluation across both classes follows the invariance-testing paradigm \cite{ribeiro2020beyond}. Prior SMS security evaluations perturb only malicious messages and assess false positives on unmodified benign text \cite{salman2024investigating}. \textit{Third}, we treat the prompt as an experimental variable rather than a fixed harness, since a generative detector may assign different labels to the same message under semantically equivalent instructions. \textit{Fourth}, we analyze the rationale  generated by a model, and not only the label it assigns. Taken together, these differences mean that accuracy alone cannot describe how a language model-driven generative detector behaves under various textual perturbations.

%% file: methodology.tex
\label{sec:method}

\begin{figure*}[!t]
    \centering
    \includegraphics[width=0.65\linewidth]
    {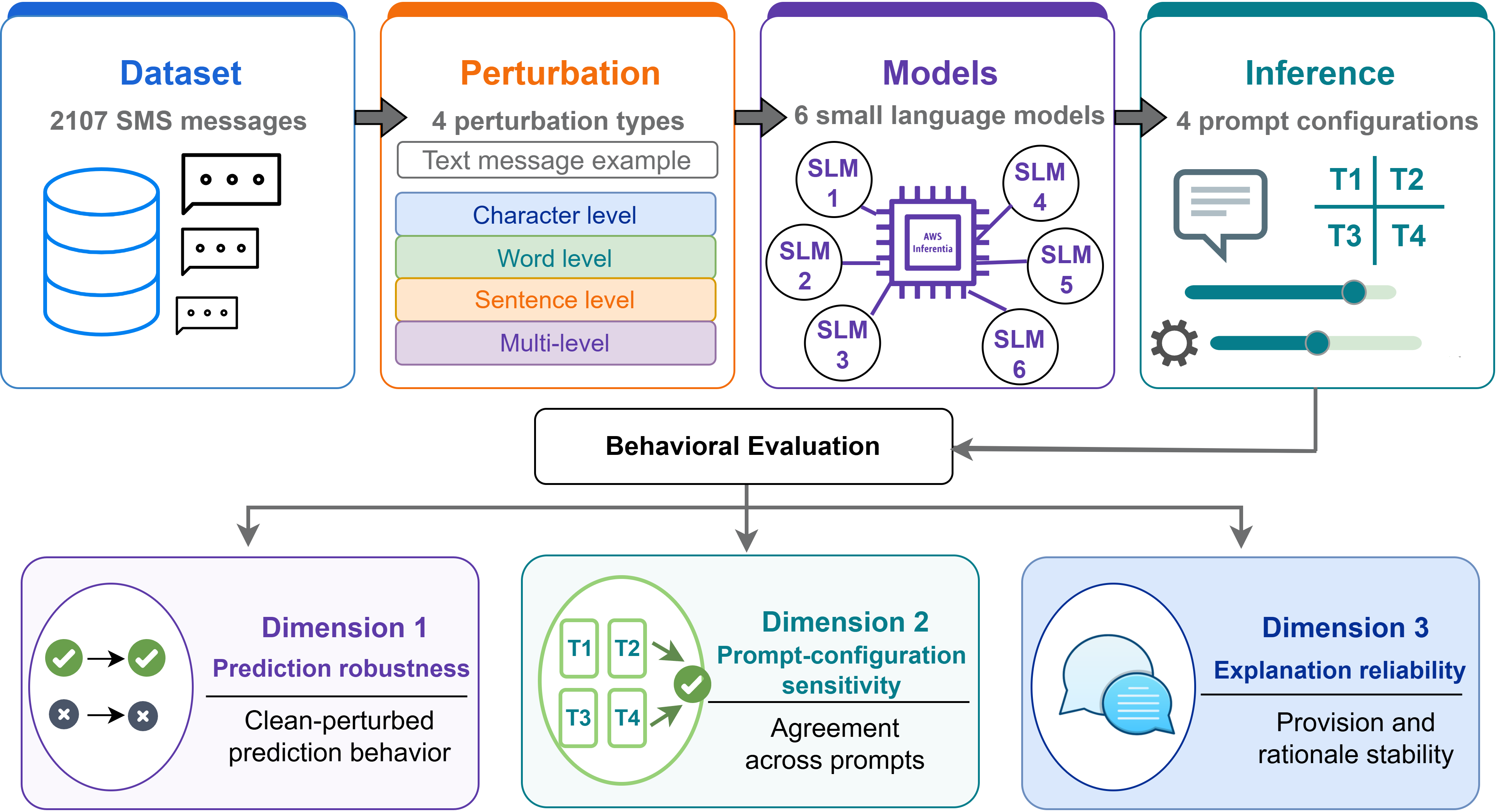}
    \caption{Overview of Experimental Methodology}
    \label{fig:method-fig}
\end{figure*}

This section provides the experimental design and evaluation methods for this study, an overview of the methodology is shown in in Fig. \ref{fig:method-fig}. 

\subsection{Dataset}

We initially construct a balanced dataset of 2110 messages, with 1055 smishing messages from \textit{Smishtank} \cite{timko2024smishing} and 1055 benign messages selected from the ham class of the Mishra and Soni dataset \cite{mishra2022sms}. We select the benign messages using uniform random sampling (without replacement). Throughout this paper, ham refers to messages labeled as non-smishing or benign in the source dataset. The final evaluation set contains $2107$ messages, comprising $1055$ smishing and $1052$ benign messages. A small number of source messages excluded during perturbation generation are described in Section \ref{subsec:pert-impl}. The near-balanced class distribution limits the influence of class imbalance on accuracy and transition-based metrics. Each source message is assigned a unique identifier so that its clean version, perturbation variants, prompt configurations, and model outputs can be matched throughout the analysis. All results are reported over this evaluation set.

\subsection{Perturbation Framework}
\label{subsec:meth-pert}

We consider a black-box adversary who modifies an SMS message to evade an SLM-based smishing detector while preserving the message’s intended meaning and actionable payload. The attacker may alter spelling, spacing, word choice, and phrasing at character, word, sentence, or multi-level \cite{ampel2023benchmarking, Kumar2026lb, salman2024investigating}. However, URLs, phone numbers, and other structured tokens must remain intact and actionable, because a message that no longer delivers its payload has no value to the attacker. We therefore treat perturbations that substantially alter the message meaning or disable its payload as invalid attacks rather than successful evasions. Fig. \ref{fig:perturb-pipe} (Appendix \ref{app:pert-pip}) summarizes the perturbation attack pipeline, including payload masking, generation at four perturbation levels, semantic-similarity filtering, and retention of valid variants.

The attacker has no access to the detector’s parameters, gradients, confidence scores, or other model-specific information. Perturbations are therefore not optimized against a particular model. Instead, they simulate practical surface-level manipulations associated with SMS scam evasion. Real-world reports show that scammers alter message text, sender identifiers, and URLs to bypass filtering systems, and use similar-looking identifiers to impersonate brands and organizations \cite{agarwal2025overview}. Our perturbations include homoglyph substitution, injected spacing, misspellings, synonym replacement, and paraphrasing, consistent with adversarial-text techniques previously discussed for SMS spam classification \cite{Kumar2026lb}. This setting evaluates robustness to practical text obfuscation and excludes attacks that simply remove or destroy malicious content.

\subsubsection{Perturbation levels}
Following the four-category SMS evasion taxonomy listed in \cite{salman2024investigating}, we generate character, word, sentence, and multi-level perturbations, and apply each to both smishing and benign messages. Character-level perturbations modify individual characters within words, word-level perturbations replace words with semantically similar alternatives, sentence-level perturbations paraphrase the full message, and multi-level perturbations combine modifications across these levels. Table \ref{tab:perturbation-examples} (Appendix \ref{app:pert-ex}) provides an example of how the framework transforms one message at the character, word, sentence, and multi-level.

\subsubsection{Design principle}

Perturbations are applied to randomly selected eligible tokens without using model-specific signals to choose which parts of a message to modify. Structured elements that carry the attack payload, including URLs and protected alphanumeric identifiers, are excluded from modification to avoid altering
the message’s functionality. This design provides a model-agnostic evaluation of behavioral robustness under practical SMS obfuscation.

\subsubsection{Semantic Validation}
To reduce semantic drift, we compare each perturbed message with its source message using sentence-embedding cosine similarity and retain only variants that meet a predefined similarity threshold. Section \ref{subsec:pert-impl}
reports the embedding model, threshold value, and manual inspection procedure for near-threshold variants. Because the perturbations preserve labels by design, each retained variant keeps the reference label of its source message.

\subsection{Models and Prompt Configurations}
\label{subsec:models-prompts}
We evaluate a total of 6 open-weight instruction-tuned SLMs as summarized in Table \ref{tab:models}. These models are {\em Qwen3.5-4B}, {\em Qwen3.5-9B}, {\em Gemma-4-E4B-it}, {\em Llama-3.2-3B-Instruct}, {\em Llama-3.1-8B-Instruct}, and {\em Phi-4-mini-instruct}. Here, {\em Gemma-4-E4B-it} contains 8B total parameters but is designated E4B based on its 4.5B effective parameter count, while the multi-modal {\em Qwen3.5-9B} checkpoint contains approximately 10 billion total parameters when all components are counted.

The selected models range from approximately 3 to 10 billion parameters and represent several widely used model families and architectures. This selection includes two within-family size comparisons, {\em Qwen3.5-4B} versus {\em Qwen3.5-9B} and {\em Llama-3.2-3B} versus {\em Llama-3.1-8B}, and includes Gemma and Phi as additional compact instruction-tuned models. This set allows us to test whether larger models in the same family perform better in clean accuracy, prediction robustness, prompt-configuration sensitivity, and explanation reliability.

Each clean and perturbed message is evaluated under four prompt configurations that differ in role framing and output mode. The \textit{neutral prompts} ask the model to classify the message without assigning a specific role, while the \textit{expert prompts} frame the model as a cybersecurity expert. The \textit{label-only prompts} request only the final label, while the \textit{explanation-required prompts} also request a rationale. This produces four configurations, which we denote as T1 (neutral, label-only), T2 (expert, label-only), T3 (neutral, explanation-required), and T4 (expert, explanation-required). The same four configurations are applied to every message for all evaluated models. All models are evaluated zero-shot, without fine-tuning, in-context (few-shot) examples, or chain-of-thought prompting. Each prompt contains only a task instruction, an output-format directive, and the SMS message, optionally preceded by an expert-persona system message. Model outputs are parsed for the required final label, and outputs without a valid label are recorded as unparsed. The full prompt templates are provided in the Appendix \ref{app:prompts}. 

\begin{table}[!h]
\centering
\caption{Models evaluated in this study.}
\label{tab:models}
\footnotesize
\setlength{\tabcolsep}{4pt}
\resizebox{0.95\columnwidth}{!}{%
\begin{tabularx}
{\columnwidth}{lccc}
\toprule
\textbf{Model} & \textbf{Identifier} & \textbf{Params.} \\
\midrule
Phi-4-mini \cite{abouelenin2025phi}
& microsoft/Phi-4-mini-instruct
& 3.8B \\

Gemma-4-E4B \cite{gemmateam2026gemma4}
& google/gemma-4-E4B-it
& {8B (4.5B eff.)} \\

Llama-3.2-3B \cite{llama3_2024}
& meta-llama/Llama-3.2-3B-Instruct
& 3B \\

Llama-3.1-8B \cite{meta2024llama318binstruct} 
& meta-llama/Llama-3.1-8B-Instruct
& 8B \\

Qwen3.5-4B \cite{qwen3.5}
& Qwen/Qwen3.5-4B
& 4B \\

Qwen3.5-9B \cite{qwen3.5}
& Qwen/Qwen3.5-9B
& 10B \\
\bottomrule
\end{tabularx}
}
\end{table}

\subsection{Evaluation Dimensions and Metrics}
\label{subsec:eval-dim}
\subsubsection{Prediction robustness}

We evaluate \textit{prediction robustness} by comparing each model's predictions on clean messages with its predictions on the corresponding perturbed versions. We report the change in accuracy as  $\Delta\mathrm{Accuracy}$. We calculate $\Delta\mathrm{Accuracy}$ at the source-message level. For each source message, we compare the correctness of its clean prediction with the average correctness across its retained perturbed variants. We then average these differences across source messages so that each message receives equal weight. Positive values indicate accuracy degradation after perturbation, while negative values indicate improvement.  For smishing messages, we measure the \textit{attack success rate (ASR)} as the rate at which originally correct smishing predictions change to benign after perturbation. For benign messages, we measure the  \textit{benign-flip rate} as the rate at which originally correct benign predictions change to smishing after perturbation. For both metrics, we first average outcomes across the retained variants of each source message and then across eligible source messages. These metrics distinguish successful evasion from incorrect smishing predictions on perturbed benign messages. We consider unparsed outputs incorrect and treat them as changed predictions. However, they do not count as successful evasions or benign flips because they do not contain a valid new label.

\subsubsection{Prompt-configuration sensitivity}

We evaluate prompt-configuration sensitivity as whether a model assigns the same label to a message across the four prompt configurations. For each message, \textit{majority agreement} is the proportion of configurations that produce the most common label, and \textit{complete agreement} equals $1$ when all four configurations produce the same label and $0$ otherwise. We report the \textit{complete agreement rate} as the proportion of messages with complete agreement. Lower agreement indicates greater prompt-configuration sensitivity. Because the configurations differ in both role framing and output mode, this analysis does not determine which prompt feature causes any observed prediction difference. Section \ref{subsec:expl-eff} and section \ref{subsec:expr-eff} examine the two features separately.

\subsubsection{Explanation Reliability}
\label{subsec:exp-rel}

We evaluate explanation reliability for the two explanation-required configurations (T3 and T4). Throughout this paper, we use \textit{rationale} in the free-text sense to refer to a natural-language justification a model generates alongside its label, rather than in the extractive sense of a selected subset of input tokens. We use the term similarity score to refer to the value assigned to an individual rationale pair, while {\em stability} refers to the aggregate similarity observed across such pairs, as reported in Table \ref{tab:matched_baseline}  and Table \ref{tab:truepair} (Appendix \ref{app:rationale-stability}). We do not define a fixed similarity threshold for stability. Instead, we characterize stability relatively, by how similar true-pair rationales are and whether that similarity exceeds the matched same-label baseline.

\noindent \textbf{Rationale provision:}
We first determine whether the model provides a usable rationale when one is requested. For each explanation-required generation, we remove the final-label expression and treat the remaining text as the rationale, regardless of whether it appears before or after the label. A rationale is considered usable when it contains at least 10 non-whitespace characters. Rationale provision is calculated as the proportion of explanation-required generations that contain a usable rationale.

\noindent \textbf{True-pair rationale stability:} We compare the rationale generated for a clean message with the rationale generated for its corresponding perturbed version. We call this clean–perturbed combination a true pair. A true pair is eligible only when the model classifies both the clean message and its perturbed variant correctly and produces usable rationales for both. For each pair $i$, let $m_i$ denote the clean message and $\tilde{m}_i$ its corresponding perturbed version. The index $i$ identifies an eligible clean–perturbed pair. Therefore, a clean message may appear in multiple true pairs if it has multiple retained perturbed variants. Let $R(m)$ denote the rationale generated for message $m$. We calculate true-pair rationale similarity as

\begin{equation}
S_i^{\mathrm{true}}
=
\operatorname{sim}\!\left(R(m_i),R(\tilde{m}_i)\right)    
\label{eq:s-true}
\end{equation}


where in Eq. \eqref{eq:s-true}, $\operatorname{sim}(\cdot,\cdot)$ is a similarity metric applied to the two rationales. We compute  similarity using four complementary metrics. BERTScore F1 \cite{zhang2019bertscore} compares contextual token representations. Sentence-embedding cosine similarity \cite{reimers2019sentence} encodes each rationale as an all-MiniLM-L6-v2 vector and measures their overall semantic similarity. ROUGE-L F1 \cite{lin2004rouge} measures sequence overlap through the longest common subsequence, and Jaccard similarity \cite{jaccard1901etude} measures token-set overlap. We use the F1 variants of BERTScore and ROUGE-L to balance their precision and recall components. Together, these metrics capture semantic similarity and lexical overlap.

\noindent \textbf{Matched same-label baseline: }High true-pair similarity could arise from generic wording that a model repeatedly produces for messages receiving the same label. We construct a matched same-label baseline to control for this possibility. For each eligible true pair $i$, we randomly select a different clean message $n_i$ with a usable rationale. The same model must assign $n_i$ the same predicted label as $m_i$, under the same prompt configuration. The perturbation type and random seed of the true pair are copied to the baseline record so that the true-pair and baseline comparisons receive equal weight. For deterministic sentence-level paraphrases, the seed is treated as absent. The clean rationale $R(m_i)$ remains as the anchor, and the baseline similarity is defined in Eq. \ref{eq:s-base}:

\begin{equation}
S_i^{\mathrm{base}} = \operatorname{sim}(R(m_i), R(n_i))  
\label{eq:s-base}
\end{equation}


We then compute the pairwise gap as

\begin{equation}
G_i = S_i^{\mathrm{true}} - S_i^{\mathrm{base}}  
\label{eq:rationale-gap}
\end{equation}

As defined in Eq. \eqref{eq:rationale-gap}, a positive $G_i$ indicates that the clean rationale is more similar to the rationale for its corresponding perturbed message than to a clean rationale for an unrelated message with the same predicted label. We summarize the  true-pair scores, baseline scores, and pairwise gaps  to assess whether rationale similarity reflects message-specific consistency rather than generic same-label wording.
\subsection{Statistical Analysis}
\label{subsec:stat-ana}
Following standard bootstrap practice \cite{efron1994introduction} and cluster-level analysis guidance \cite{colin2015practitioner}, we use 1000 class-stratified bootstrap resamples at the source-message level to estimate 95\% confidence intervals for the prediction robustness and prompt configuration metrics. All records associated with a sampled source message are resampled together to preserve the dependence among variants of the same message. Attack success and benign-flip rates are calculated so that each source message contributes equally to the estimate. Table \ref{tab:prompt_agreement_attacks} (Appendix \ref{app:comp-agr}) reports confidence intervals for the complete-agreement rates. The full set of confidence intervals is provided in the accompanying repository.

%% file: experimental.tex
\subsection{Experiment Environment and Setup}
\label{subsec:mod-exe}

All experiments were conducted on an institutional high-performance computing cluster. The cluster ran Rocky Linux 8.10. Each job was allocated one NVIDIA A100-PCIE GPU with 40 GB of memory, four AMD EPYC 7713 CPU cores, and 32 GB of system memory. We implemented the experiments using Python 3.11.15, PyTorch 2.5.1, Hugging Face Transformers 5.9.0, and CUDA 12.1.

We evaluated all models without additional training or fine-tuning. The models were loaded using 16-bit floating-point precision. Inputs were formatted using each model’s chat template. We used deterministic decoding with sampling disabled. The maximum input length was 1024 tokens. We allowed up to 128 newly generated tokens for label-only prompts and 256 for explanation-required prompts. Inference was performed in batches of 16 prompts with left padding.

\subsection{Perturbation Implementation}
\label{subsec:pert-impl}
In this step, we generate character, word, sentence, and multi-level perturbations for both smishing and benign messages. For character and word-level attacks, we randomly select 30\% of the eligible tokens without replacement. At least one token is selected when eligible tokens were available. We use a fixed perturbation rate of 30\% to maintain consistent attack intensity across these two attack types. Character-level perturbations apply homoglyph substitution, intra-word spacing, or a single-character misspelling through swapping, deletion, or insertion. Word-level perturbations replace selected words with semantically similar alternatives identified using pretrained counter-fitted word vectors released by Mrkšić et al. \cite{mrkvsic2016counter}. Counter-fitting places synonyms closer together and separates antonyms in the embedding space. 
Sentence-level variants are generated using  \texttt{tuner007/pegasus-paraphrase} \cite{rajauria2020pegasus} with deterministic beam-search decoding. Multi-level perturbations are generated by sequentially applying word-level substitution, character-level modification, and sentence-level paraphrasing. Character, word, and multi-level perturbations use three random seeds, which produce up to three distinct variants per source message. Sentence-level paraphrasing is deterministic and produced one unique paraphrase per message. Duplicate sentence outputs are therefore removed before analysis.
URLs and protected alphanumeric identifiers are excluded from modification. After generation, each perturbed message was compared with its original version using the {\em all-MiniLM-L6-v2} model \cite{reimers2019sentence}. Only variants with a sentence-embedding cosine similarity of at least $0.65$ are retained. We selected the threshold by manually reviewing variants near the decision boundary. Pairs with similarity scores between $0.65$ and $0.70$ generally preserved the original intent. To illustrate, a variant with a score of $0.67$ retained the original lure despite some awkward wording. In contrast, lower-scoring variants often showed substantial semantic degradation. One variant with a score of $0.518$ was largely uninterpretable. Three very short benign messages from the full collection of $2110$ messages had no perturbation that met the threshold. We excluded these messages, which produced a final evaluation set of 2107 messages. Table~\ref{tab:perturbation_retention} reports the number of generated and retained perturbation variants after semantic-similarity filtering, together with the number of source messages for which at least one valid variant remained.

\begin{table}[!h]
\centering
\caption{Perturbation retention after semantic-similarity filtering.}
\label{tab:perturbation_retention}
\renewcommand{\arraystretch}{1.12}
\resizebox{0.92\columnwidth}{!}{%
\begin{tabular}{lcccc}
\hline
\textbf{Pert. Type} &
\textbf{Gen.Variants} &
\textbf{Ret.Variants} &
\textbf{Ret. Rate} &
\textbf{Unique Ret. Msg.} \\
\hline
Character   & 6,330 & 5,339 & 84.3\% & 2,045 \\
Word        & 6,330 & 5,611 & 88.6\% & 2,080 \\
Sentence    & 2,110 & 1,637 & 77.6\% & 1,637 \\
Multi-level & 6,330 & 2,265 & 35.8\% & 1,329 \\
\hline
\end{tabular}%
}

\vspace{3pt}
\begin{minipage}{\columnwidth}
\scriptsize
Pert. = perturbation; Gen.  = generated;
Ret. = retained;  Unique Ret. Msg. =
unique source messages with at least one retained variant.
\end{minipage}
\end{table}

\subsection{Evaluation Procedure and Metric Computation}
\label{subsec:eval-proc}

Model outputs were  matched to source messages using the message identifier, model, prompt configuration, and perturbation type. For character, word, and multi-level perturbations, the random seed distinguished  multiple variants of the same message. Sentence-level paraphrasing contributed one variant per message. We analyzed each perturbation type separately, and all metrics were computed as defined in Section \ref{subsec:eval-dim}. Across all evaluated generations, 23 of 50568 clean outputs and 182 of 356448 perturbed outputs were unparsed, or approximately 0.05\% in both groups. We count unparsed outputs as incorrect when calculating accuracy. However, we do not count them as ASR or benign-flip events because they contain no valid replacement label. For prediction robustness, each perturbed prediction was paired with the corresponding clean prediction from the same model and  prompt configuration. We computed $\Delta\mathrm{Accuracy}$ at the source-message level by first averaging correctness across each message's retained variants and then averaging across source messages. Attack success and benign-flip rates used the same source-message weighting. For prompt-configuration sensitivity, we grouped each message’s predictions across the four configurations and calculated majority agreement and complete agreement. For explanation reliability, we calculated rationale provision, and compared eligible true pairs using the four similarity metrics defined in Section \ref{subsec:exp-rel}, and constructed a matched same-label baseline for each eligible true pair. Each pair received equal weight when we computed mean similarities. All analyses were implemented in Python. Intermediate outputs and aggregated results are stored in JSON and JSONL formats to support validation and reproducibility. Example files are provided in the accompanying repository.

%% file: results.tex
The results are organized around the three evaluation
dimensions and their corresponding research questions.

\subsection{Prediction robustness (Dimension 1)}
This subsection addresses \textit{RQ1} by examining model performance before and after perturbation.

\subsubsection{Clean-Message Accuracy}
\label{subsec:clean}

\begin{figure}[!t]
  \centering
  \includegraphics[width=0.72\columnwidth]{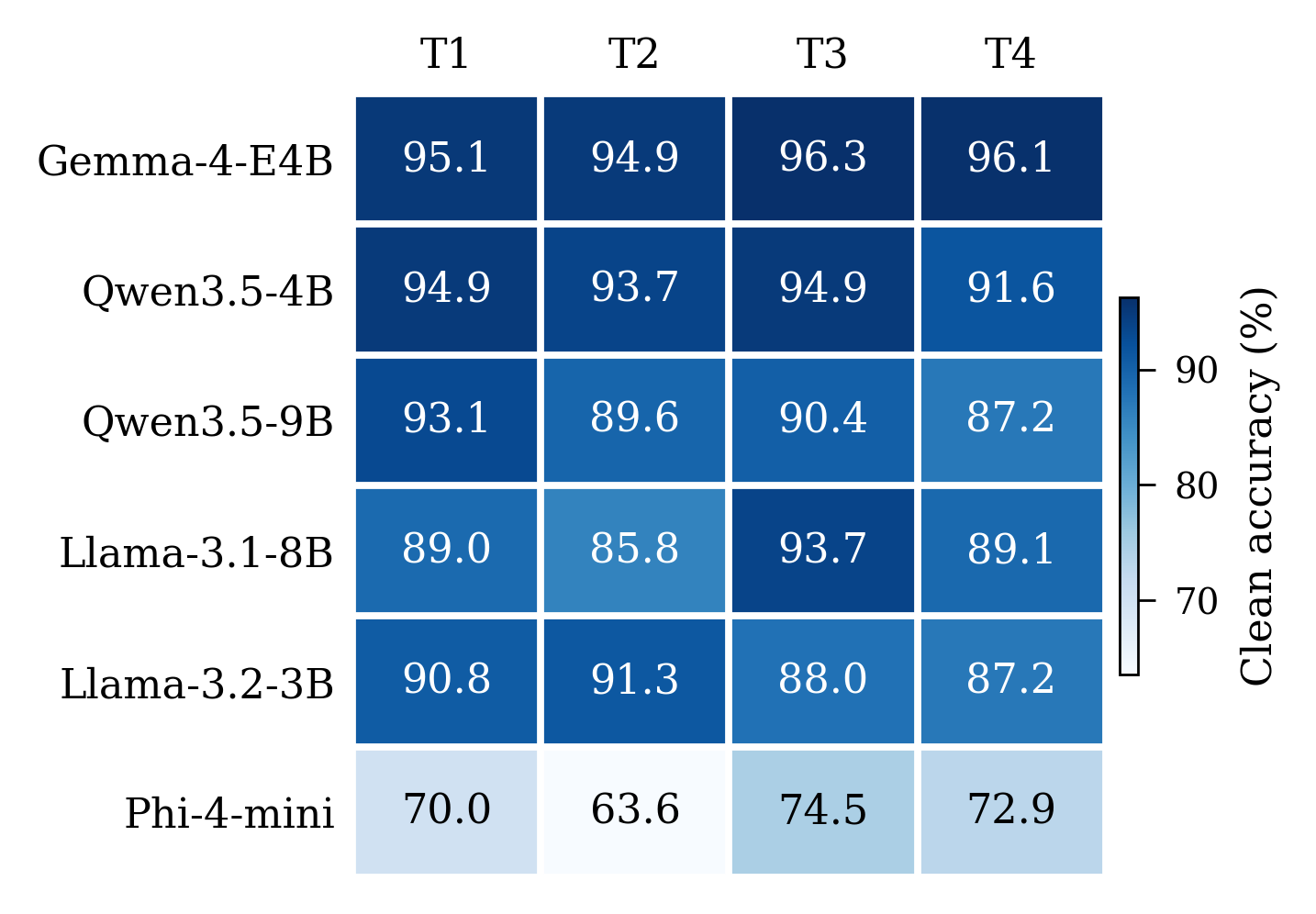}
  \caption{Clean-message accuracy (\%) by model and prompt
  configuration. T1: neutral, label-only; T2: expert, label-only;
  T3: neutral, explanation-required; T4: expert,
  explanation-required.}
  \label{fig:clean_accuracy}
\end{figure}

Clean-message accuracy varies across models and prompt configurations, as shown in Fig. \ref{fig:clean_accuracy}. Gemma-4-E4B-it achieves the highest overall accuracy (95.6\%), followed by Qwen3.5-4B  (93.8\%), while Phi-4-mini has the lowest overall accuracy (70.2\%). Within the evaluated model families, Qwen3.5-4B outperforms Qwen3.5-9B, while the two Llama models perform similarly. Thus, a larger parameter count does not consistently correspond to higher clean-message accuracy within this model set. Differences in architecture, training data, and model generation may also contribute, but we do not isolate their individual effects.

\subsubsection{Accuracy Change Under Perturbation}
\label{sec:acc-change}
Fig.~\ref{fig:delta_accuracy} (Appendix \ref{app:prediction}) shows that character-level perturbations generally cause the largest accuracy losses among the retained variants, although the most affected prompt configuration varies across models. Sentence-level paraphrasing improves accuracy in several configurations. However, these improvements do not necessarily indicate stronger robustness because corrected errors may offset new smishing-to-ham failures. We therefore interpret $\Delta$Accuracy together with ASR and benign-flip rates.

\subsubsection{Smishing Evasion}
\label{subsec:sm-ev}

\label{subsec:evasion}

\begin{figure}[!t]
    \centering
    \includegraphics[width=0.72\columnwidth]{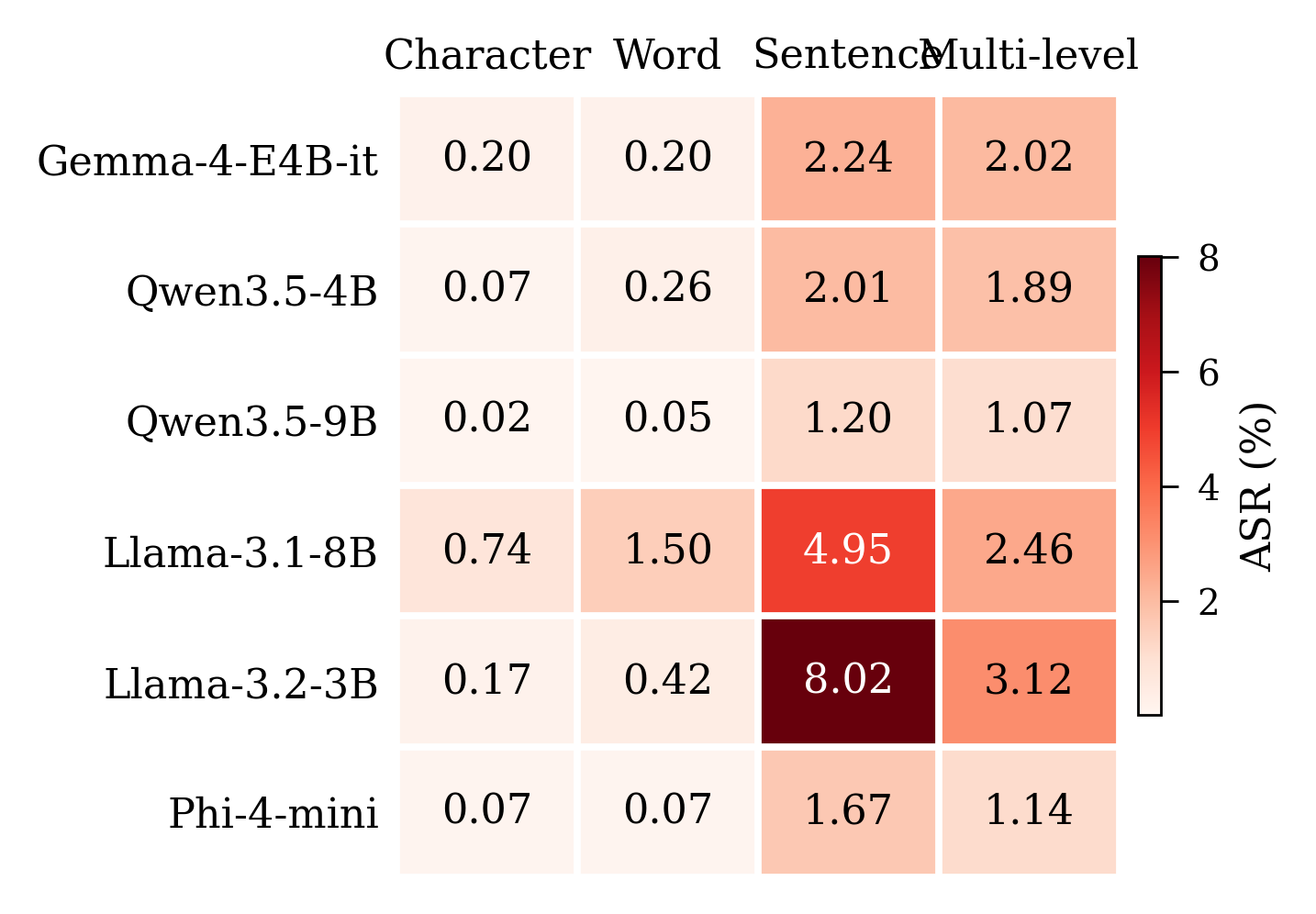}
    \caption{Attack success rate (\%) by  perturbation type. }
    \label{fig:fig_asr}
\end{figure}

Fig.~\ref{fig:fig_asr} summarizes ASR across perturbation types, while Fig.~\ref{fig:asr_panels} (Appendix \ref{app:prediction}) provides the prompt-level results. Sentence-level paraphrasing generally produces the highest ASR among the retained variants. The largest prompt effect appears for Llama-3.2-3B, which has lower ASR under explanation-required prompts than under label-only prompts. Gemma-4-E4B, the two Qwen models, and Phi-4-mini show lower sentence-level ASRs. Character and word-level perturbations generally have low ASRs, while multi-level perturbations produce intermediate results. Overall, ASR varies across models and prompt configurations.

\subsubsection{Benign Message Flips}
\label{subsec:benign-flip}

\begin{figure*}[!t]
  \centering
  \includegraphics[width=0.70\textwidth]{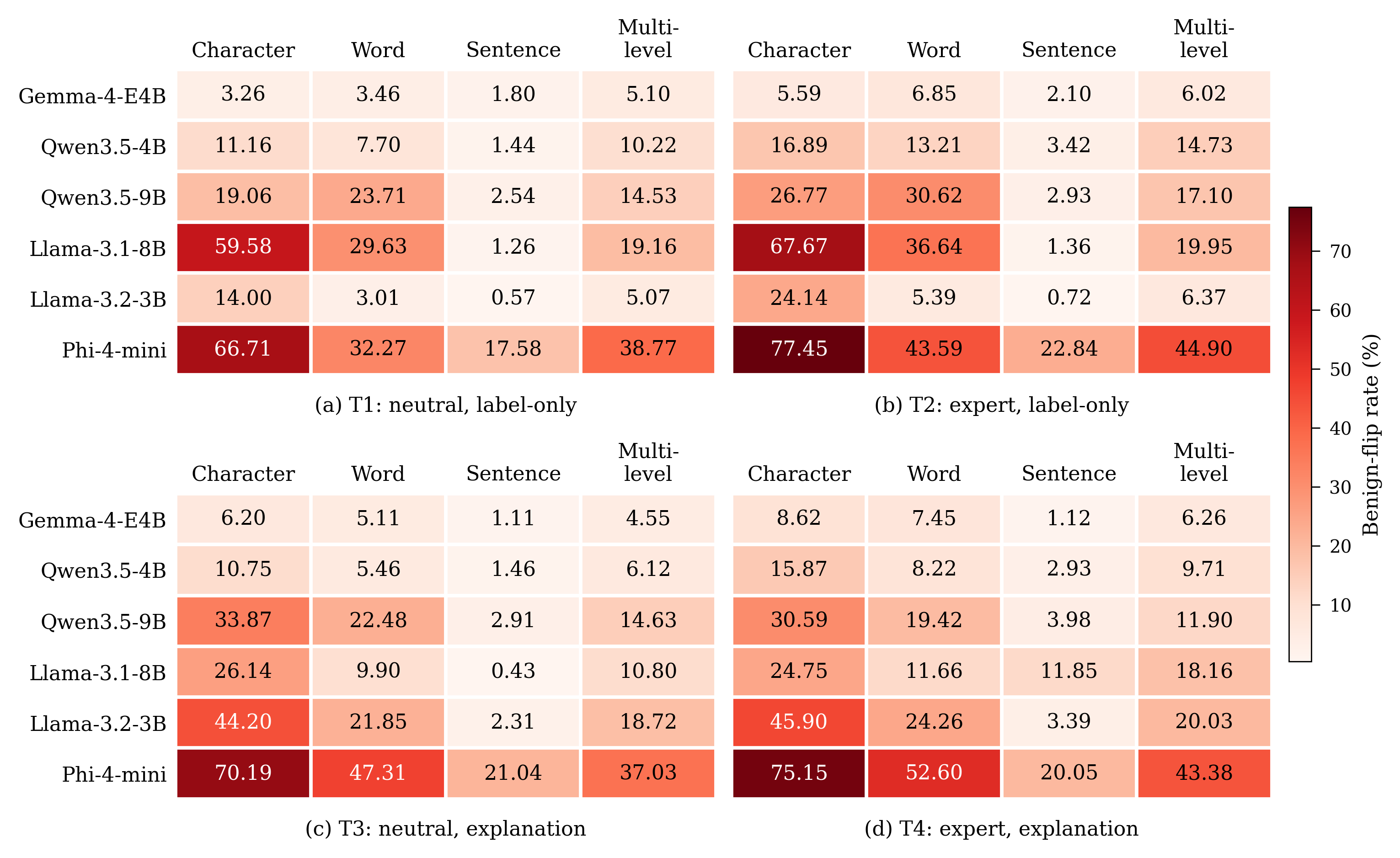}
  \caption{Benign-flip rate (\%) by model, perturbation type, and per-prompt. The rate is calculated over ham
  messages correctly classified before perturbation}
\label{fig:benign-flip}
\end{figure*}

Fig.  \ref{fig:benign-flip} shows that character-level perturbations generally produce the highest observed benign-flip rates among the retained variants. Phi-4-mini is consistently the most affected, while Gemma-4-E4B-it remains comparatively stable. The rates vary across models and prompts, which shows that perturbations affect legitimate messages differently. Therefore, low ASR alone does not indicate strong robustness. Evaluations should consider both smishing-to-ham evasion and ham-to-smishing benign flips.

\subsubsection{Effects of Perturbations on Predictions}
\label{subsec:per-eff}

Table \ref{tab:transitions} (Appendix \ref{app:prediction}) separates prediction changes into newly introduced and corrected false positives and false negatives. Character, word, and multi-level perturbations reduce accuracy mainly by introducing new false positives. Sentence-level paraphrasing shows a different pattern. For four of the six models, corrected errors outnumber newly introduced errors, which explains the observed gains in aggregate accuracy. These gains may reflect the correction of existing false positives rather than improved smishing detection. Overall, sentence-level paraphrasing produces the highest observed evasion rate among the retained variants, while character-level perturbation poses the greater threat of new false positives. These results describe observable output changes rather than the models' internal decision processes.

\subsection{Prompt-Configuration Sensitivity (Dimension  2).}

\label{subsec:prompt-sen}

This section addresses \textit{RQ2} by examining how predictions vary across prompt configurations and by separating the effects of output mode and role framing.

\subsubsection{Overall Prompt Agreement}

\begin{figure}[!h]
  \centering
  \includegraphics[width=0.72\columnwidth]{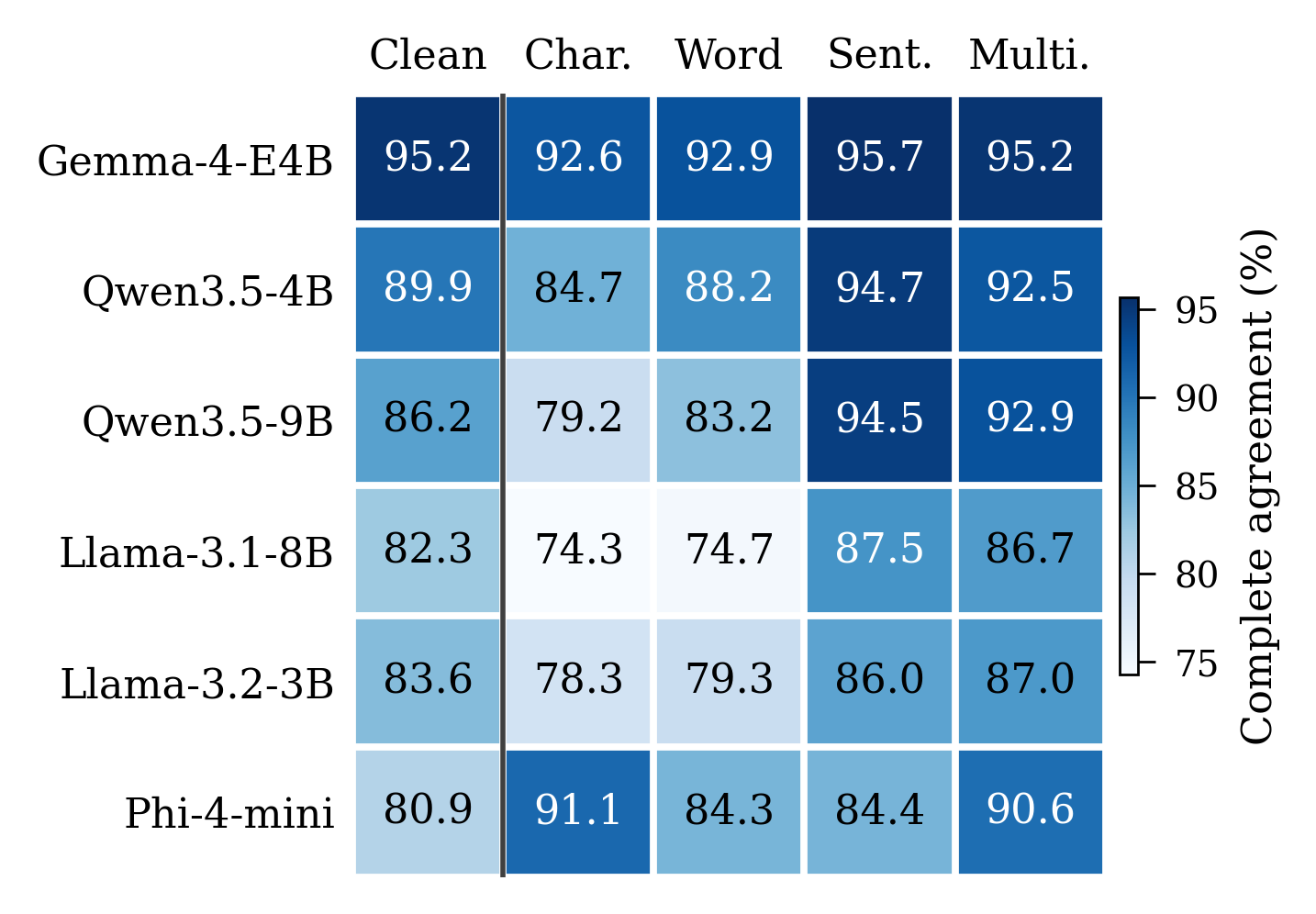}
  \caption{Complete agreement (\%) across the four prompt
  configurations, by message condition. Char.: character; Sent.:
  sentence; Multi.: multi-level. }
  \label{fig:prompt_agreement}
\end{figure}

Fig. \ref{fig:prompt_agreement} shows high but incomplete agreement across prompt configurations. Gemma-4-E4B-it achieves the highest majority and complete agreement rates at 98.4\% and 95.2\%, respectively. Phi-4-mini has the lowest complete agreement rate at 80.9\%. Depending on the model, at least one prompt produces a different label for 4.8--19.1\% of clean messages. These results show that semantically similar prompts can change predictions even when the classification task remains the same.

\subsubsection{Effect of Explanation Requirement}
\label{subsec:expl-eff}

Table \ref{tab:disagreement} (Appendix \ref{app:prompt-sensitivity}) compares label-only and explanation-required prompts through the T1–T3 and T2–T4 pairs. Disagreement ranges from 3.27\% to 13.10\% under neutral framing and from 2.61\% to 15.80\% under expert framing. Gemma-4-E4B-it is the least affected model, while the Llama models show the largest changes. These results show that requesting an explanation can change the predicted label rather than simply add explanatory text.

\subsubsection{Effect of Expert Framing}
\label{subsec:expr-eff}
Table~\ref{tab:expert_accuracy} shows that expert framing generally reduces clean-message accuracy. For label-only prompts, accuracy decreases for five of the six models, with changes ranging from $-0.19$ percentage points for Gemma-4-E4B-it to $-6.41$ points for Phi-4-mini. Llama-3.2-3B is the only model that improves, with an increase of $0.57$ points. For explanation-required prompts, expert framing reduces accuracy for all six models, with the largest decrease observed for Llama-3.1-8B at $4.6$ points. Overall, the effect of expert framing varies across models and output modes, but it generally introduces a small reduction in clean-message accuracy.

\begin{table}[!h]
\centering
\caption{Effect of expert framing on clean-message accuracy. Changes are reported in percentage points.}
\label{tab:expert_accuracy}
\resizebox{0.85\columnwidth}{!}{%
\begin{tabular}{lcccccc}
\hline
\textbf{Model} &
\textbf{T1} &
\textbf{T2} &
\textbf{$\Delta_{2-1}$} &
\textbf{T3} &
\textbf{T4} &
\textbf{$\Delta_{4-3}$} \\
\hline
Gemma-4-E4B-it   & 95.11 & 94.92 & -0.19 & 96.30 & 96.11 & -0.19 \\
Qwen3.5-4B       & 94.92 & 93.69 & -1.23 & 94.87 & 91.65 & -3.23 \\
Qwen3.5-9B       & 93.07 & 89.61 & -3.46 & 90.37 & 87.19 & -3.18 \\
Llama-3.1-8B     & 88.99 & 85.76 & -3.23 & 93.74 & 89.13 & -4.60 \\
Llama-3.2-3B     & 90.75 & 91.31 & +0.57 & 88.04 & 87.19 & -0.85 \\
Phi-4-mini       & 70.05 & 63.64 & -6.41 & 74.51 & 72.95 & -1.57 \\
\hline
\end{tabular}%
}
\end{table}

\subsubsection{Model-Level Prompt-configuration Sensitivity}

We assess model-level prompt-configuration sensitivity using complete agreement across the four prompt configurations. Higher complete agreement indicates lower sensitivity to prompt changes as reported in Table \ref{tab:prompt_agreement_attacks} (Appendix \ref{app:comp-agr}). On clean messages, Gemma-4-E4B-it has the highest complete-agreement rate at 95.2\%, followed by Qwen3.5-4B at 89.9\%. Phi-4-mini has the lowest rate at 80.9\%, while the remaining models range from 82.3\% to 86.2\%. These results show that prompt-configuration sensitivity varies across models even when the underlying message and classification task remain unchanged.

Character and word-level perturbations reduce complete agreement for five of the six models, which means that the four prompt configurations are more likely to produce different labels after these perturbations. Sentence-level paraphrasing increases complete agreement for all six models, while multi-level perturbation increases agreement for five models and leaves Gemma-4-E4B-it unchanged. Phi-4-mini is an exception under character-level perturbation because its complete-agreement rate increases. However, the same perturbation produces benign-flip rates ranging from 66.71\% to 77.45\% for Phi-4-mini, as shown in Section \ref{subsec:benign-flip}. This increase in agreement therefore reflects greater consistency in labeling legitimate messages as smishing and should not be interpreted as improved robustness.

Overall, these results answer \textit{RQ2} by showing that SLM predictions are generally consistent across prompt configurations, although some models exhibit greater sensitivity to changes in role framing and output mode.

\subsection{Explanation reliability (Dimension 3).}


\label{sub:exp-rel}

This section addresses \textit{RQ3} through the three components defined in Section \ref{subsec:exp-rel}:   rationale provision, true-pair rationale stability, and the matched same-label baseline.

\subsubsection{Rationale Provision}
Rationale provision was consistently high for most models, which indicates that they generally produced a rationale when requested (Table~\ref{tab:instruction_compliance}). Qwen3.5-4B, Qwen3.5-9B, Gemma-4-E4B-it, and Phi-4-mini-instruct achieved complete provision under both explanation-required prompt configurations, while Llama-3.2-3B-Instruct showed near-complete provision at 99.95\%. In contrast, Llama-3.1-8B-Instruct was substantially affected by prompt framing. Its provision rate increased from 41.45\% under neutral framing to 78.94\% under expert framing. These results show that most models reliably provide a rationale when requested, but role framing can strongly affect rationale provision for some models.

\begin{table}[!h]
\centering
\caption{Rationale provision (\%) for explanation-required prompts}
\label{tab:instruction_compliance}
\resizebox{0.73\columnwidth}{!}{%
\begin{tabular}{lcc}
\hline
\textbf{Model} &
\textbf{Neutral, T3 (\%)} &
\textbf{Expert, T4 (\%)} \\
\hline
Gemma-4-E4B-it & 100.00 & 100.00 \\
Qwen3.5-4B     & 100.00 & 100.00 \\
Qwen3.5-9B     & 100.00 & 100.00 \\
Llama-3.1-8B   & 41.45  & 78.94  \\
Llama-3.2-3B   & 99.95  & 99.95  \\
Phi-4-mini     & 100.00 & 100.00 \\
\hline
\end{tabular}%
}
\end{table}

\subsubsection{True-Pair Rationale Stability}
Table \ref{tab:truepair} (Appendix~\ref{app:rationale-stability}) reports rationale similarity by model and perturbation type. Across models, BERTScore and sentence cosine similarity are relatively high, while ROUGE-L and Jaccard similarity are lower. Word-level perturbations generally produce the highest similarity, while multi-level perturbations produce the lowest. Sentence-level paraphrasing also reduces similarity compared with character and word-level perturbations, particularly for the lexical metrics. Overall, rationales often retain their general meaning even when the wording and specific cues change, while multi-level perturbations generally result in the lowest similarity.

\subsubsection{Matched Same-Label Baseline}

To determine whether true-pair similarity reflects message-specific stability rather than generic same-label wording, we compare each clean rationale with a clean rationale for an unrelated message generated by the same model under the same prompt configuration and assigned the same predicted label. Table \ref{tab:matched_baseline} shows that mean true-pair similarity exceeds the matched baseline across all four metrics. The mean gap is 0.030 for BERTScore, 0.184 for sentence cosine similarity, 0.136 for ROUGE-L, and 0.143 for Jaccard similarity. These positive mean gaps indicate that clean and perturbed rationales preserve message-specific content beyond generic same-label wording.

\begin{table}[!h]
\centering
\caption{True-pair similarity compared with the matched same-label baseline.}
\label{tab:matched_baseline}
\resizebox{0.73\columnwidth}{!}{%
\begin{tabular}{lccc}
\hline
\textbf{Metric} &
\textbf{True Pair} &
\textbf{Baseline} &
\textbf{Gap} \\
\hline
BERTScore F1       & 0.9147 & 0.8849 & 0.0298 \\
Sentence cosine    & 0.8452 & 0.6609 & 0.1843 \\
ROUGE-L F1         & 0.4485 & 0.3124 & 0.1361 \\
Jaccard similarity & 0.4250 & 0.2820 & 0.1430 \\
\hline
\end{tabular}%
}
\end{table}

%% file: limits.tex
 \textbf{Low attack success does not imply robustness.}
Sentence-level paraphrasing is the strongest evasion threat under our threat model. In contrast, character-level noise rarely leads to successful evasion. However, it reduces detector reliability in a different way by causing many legitimate messages to be misclassified as smishing, with up to 77.45\% for Phi-4-mini. These false positives do not represent successful attacks, but they still have practical consequences. A filter that misclassifies ordinary messages because of minor text noise may lose user trust and may eventually be disabled. A model can therefore have a near-zero ASR while still being unreliable in practice. Its apparent robustness may come from overpredicting smishing rather than accurately separating smishing from legitimate messages. Evaluations that report only attack success rates may incorrectly rank these models as the most robust. Reporting benign flips alongside ASR provides a more accurate assessment.

 \textbf{Robustness is a property of the model and prompt together.}
Prompt configuration does not merely add explanatory text. It changes
what the model does under perturbation, and it does so in
model-specific directions. Requiring an explanation reduces
Llama-3.1-8B's character-level benign-flip rate from 67.67\% to
24.75\% under expert framing, but raises Llama-3.2-3B's from 24.14\%
to 45.90\% under the same change. Two models from the same family
respond to an identical prompt modification in opposite directions.
Requiring an explanation also changes the predicted label for up to
15.80\% of clean messages, as reported in Table \ref{tab:disagreement} (Appendix \ref{app:prompt-sensitivity}). Robustness metrics, such as ASR and benign-flip rate, measured using a single prompt reflect the performance of a specific model--prompt combination rather than the model alone. Consequently, these results may not generalize to different prompts used in real-world deployment. 

 \textbf{Stable rationales are a consistency signal, not a trust signal.}
On average, true-pair rationales are more similar than unrelated clean rationales generated under the same model and prompt configuration with the same predicted label. This suggests that the rationales remain tied to the specific message and are generally stable after perturbation. This suggests that rationale stability may provide a useful consistency signal in detectors that generate explanations. However, because our evaluation focuses on observable model behavior, rationale stability does not prove that the rationales reflect the model’s actual decision process. Rationales may remain stable while still failing to explain how the model reached its prediction \cite{turpin2023language}.
\subsection{Limitations}

Our evaluation has several limitations. First, character and word-level perturbations were applied at a fixed intensity of 30\%, so we did not examine the effects of varying attack strength. Comparisons across perturbation types are also not fully controlled because each type modifies a different amount of text, and semantic filtering retained different subsets of messages. Second, our prompt analysis covers only the tested templates. Other wording, few-shot examples, personas, or output formats may produce different results. Third, we evaluated instruction-tuned models without fine-tuning and greedy decoding for all models, with sampling disabled and no beam search. Fine-tuning may improve robustness \cite{salman2025spallm}, while sampling may increase variation across runs. Although our study is motivated by on-device deployment, the experiments were conducted on GPUs rather than mobile hardware. Prior work reports different robustness patterns across simulated Android and iOS environments under noise, hallucination, and jailbreak attacks \cite{li2025secudevslm}. Fourth, the dataset consists of two English-language sources and may not reflect the language diversity of real-world SMS traffic. In addition, the semantic-similarity threshold was selected using this corpus and may not generalize to other datasets. Finally, our explanation analysis evaluates the presence and stability of rationales under perturbation, but not factual correctness, usefulness, or faithfulness to the models' internal reasoning.

%% file: conclusion.tex
\section{Conclusion}
\label{sec:conclusion}

In this paper, we evaluated the robustness of six open-weight SLMs for smishing detection under multiple text perturbations, prompt configurations, and evaluation dimensions.

Our results show that  perturbation types affect models differently. For RQ1, sentence-level paraphrasing produced the highest observed smishing-to-ham evasion rate, while character-level noise  mainly caused legitimate messages to be classified as smishing, which is an effect that attack-success metrics alone may overlook. {\em Gemma-4-E4B-it} achieved the highest clean accuracy while remaining relatively robust across perturbations and prompts, and larger models did not consistently outperform smaller models from the same family. For RQ2, predictions were generally consistent across prompts, although explanation requirements and expert framing caused model-specific label changes. For RQ3, most models reliably generated rationales when requested, and rationales remained more similar for matched clean–perturbed messages than for unrelated messages with the same label, suggesting that the rationales retained message-specific information.

Overall, the robustness of SLM-based smishing detection depends on both the model and prompt configuration. Evaluations should therefore consider both smishing-to-benign evasion and benign-to-smishing flips. Future work will evaluate multiple perturbation intensities, alternative expert personas and prompt wording, and fine-tuned SLMs to determine how these choices affect prediction robustness and rationale stability.